\documentclass[journal=jctcce,manuscript=article,layout=twocolumn,email=true]{achemso}

\setkeys{acs}{articletitle=true,etalmode=truncate,maxauthors=10}

\usepackage{mathrsfs}
\usepackage{amssymb}
\usepackage{amsmath}
\usepackage{bm}
\usepackage{graphicx}
\usepackage{braket}
\usepackage{caption}
\usepackage{subcaption}
\usepackage{adjustbox}
\usepackage[dvipsnames]{xcolor}
\usepackage{multirow}
\usepackage{listings}
\usepackage{booktabs}
\usepackage{comment}
\usepackage{lmodern}
\usepackage[colorlinks=true,citecolor=blue,linkcolor=blue,urlcolor=blue]{hyperref}

\makeatletter
\renewcommand\section{\@startsection{section}{1}{\z@}%
  {-2.5ex \@plus -1ex \@minus -.2ex}{1.2ex \@plus .2ex}%
  {\normalfont\large\bfseries}}
\renewcommand\subsection{\@startsection{subsection}{2}{\z@}%
  {-2ex \@plus -.5ex \@minus -.2ex}{0.8ex \@plus .2ex}%
  {\normalfont\normalsize\bfseries}}
\makeatother

\newcommand{\dtoprule}{\specialrule{0.4pt}{0pt}{1.5pt}\specialrule{0.4pt}{0pt}{\belowrulesep}}
\newcommand{\dbottomrule}{\specialrule{0.4pt}{\aboverulesep}{1.5pt}\specialrule{0.4pt}{0pt}{0pt}}

\title{Relativistic Four-Component Algebraic Diagrammatic Construction Theory for Ground and Excited State Linear Response Property}

\author{Sudipta Chakraborty}
\author{Achintya Kumar Dutta}
\email{achintya@chem.iitb.ac.in}
\affiliation[IIT Bombay]{Department of Chemistry, Indian Institute of Technology Bombay, Mumbai 400076, India}

\begin{document}

\noindent\makebox[\columnwidth][l]{%
\begin{minipage}{\textwidth}
\begin{abstract}
We present an implementation of linear-response theory within the four-component Dirac–Coulomb algebraic diagrammatic construction (ADC) framework, based on the intermediate state representation (ISR), for the calculation of frequency-dependent dipole polarizabilities of both ground and excited electronic states. The implementation has been carried out at the second- and third-order levels of theory, namely ADC(2) and ADC(3/2). Benchmark calculations have been performed on several sets of molecules exhibiting significant relativistic effects, with static ground- and excited-state polarizabilities compared against finite-field CCSD reference values. The excited-state polarizabilities are found to be considerably more sensitive to the treatment of electron correlation than the ground-state ones, and ADC(3/2) outperforms ADC(2) relative to the CCSD benchmark in the majority of cases. As a practical application, the frequency-dependent polarizabilities of the $^1S_0$ and $^3P_0$ clock states of the Hg atom are used to determine the magic wavelength of the corresponding clock transition.
\end{abstract}
\end{minipage}}


\clearpage
\section{Introduction}
The interaction of an atom or a molecule with an external electromagnetic field determines many of its spectroscopic and optical properties. Linear response theory describes the first-order change in a molecular observable due to a weak external perturbation, and one of the most important linear response properties is the electric dipole polarizability. It gives the first-order change in the dipole moment induced by an external electric field, i.e., it measures how easily the electronic charge density is distorted by the field. The polarizability plays a central role in dielectric behavior, intermolecular and dispersion interactions, and nonlinear optical processes.\cite{barron2009molecular, bishop1990molecular, papadopoulos2006non, cronstrand2005multi, stone2013theory} Formally, the polarizability tensor can be obtained either as the second derivative of the energy or as the first derivative of the dipole moment with respect to the field strength.\cite{norman2018principles} In linear response theory, the polarizability is obtained directly from the first-order change in the wave function under a time-dependent perturbation, without any numerical differentiation. The frequency-dependent response function has poles at the excitation energies of the system, and the corresponding residues are related to the transition moments.\cite{Olsen1985,Helgaker2012} The ground-state response is therefore directly connected to the excited-state spectrum. Excited-state polarizabilities can also be determined experimentally, particularly from spectroscopic measurements on isolated molecules in the gas phase.\cite{Bublitz97,Pauszek2014} Accurate \textit{ab initio} methods for ground- and excited-state polarizabilities are needed to interpret such measurements and to understand the underlying electronic structure.

In principle, both ground- and excited-state polarizabilities can be calculated using either the numerical finite-field method\cite{Cohen65} or analytical response theory.\cite{Olsen85, Norman05, christiansen1998response, Kristensen09Quasienergy} In the finite-field approach, the energy or the dipole moment is calculated in the presence of external electric fields of different strengths, and the polarizability is obtained by numerical differentiation. The method is easy to implement, but the computed polarizabilities depend on the choice of the field strength and the differentiation scheme, and the approach is generally restricted to static polarizabilities. Analytical response theory, on the other hand, gives the response properties directly by solving the response equations derived from perturbation theory.\cite{norman2018principles, Helgaker2012} It is free from numerical differentiation errors and allows the calculation of both static and frequency-dependent polarizabilities within the same framework. Since dynamic polarizabilities can be obtained at any frequency, the approach is well suited for spectroscopic and optical applications, but the theory and its implementation are considerably more involved.

Linear response theory has by now been formulated for most of the standard electronic structure methods. The earliest formulations were based on the random phase approximation (RPA) and time-dependent Hartree--Fock (TDHF) theory, which gave the first systematic route to frequency-dependent properties and excitation energies but neglect electron correlation beyond the mean-field level.~\cite{Dalgaard1980} Multiconfigurational linear response (MCLR) theory extended this framework to MCSCF reference states and allowed a balanced treatment of static correlation,~\cite{OlsenJorgensen1985} whereas response methods based on truncated configuration interaction (CI) are variational but not size-extensive. Coupled cluster (CC) response theory combines a size-extensive treatment of dynamic correlation with a rigorous Lagrangian-based derivation, which has led to the hierarchy of CC linear response (CC-LR) methods.~\cite{SekinoBartlett1984,KochJorgensen1990,ChristiansenCC3_1995,KochCC3Model1997} In parallel, time-dependent density functional theory (TDDFT) offers a computationally efficient route to excitation energies and response properties of large systems, although its accuracy depends on the choice of the exchange--correlation functional.~\cite{RungeGross1984,Casida1995} The algebraic diagrammatic construction (ADC) theory\cite{schirmer1982beyond,dreuw2015algebraic,schirmer2018many,schirmer1991closed,oddershede1978polarization, ODDERSHEDE198433,oddershede1987propagator,schirmer1983new,ortiz2013electron} is particularly convenient for this purpose. Its Hermitian structure, together with the intermediate state representation (ISR), makes the derivation of response properties comparatively simple.~\cite{schirmer1991closed,SchirmerTrofimov2004} The ISR gives direct access to the excited-state wave functions and the associated operator matrices, while the ADC matrix represents the shifted Hamiltonian $\hat{H}-E_0$ in the basis of intermediate states. Because this matrix is Hermitian, the spectral representation of a response function can be constructed in a straightforward manner. As a result, the ADC/ISR framework has been extended to several response properties beyond excitation energies, including static and dynamic ground-state polarizabilities,~\cite{SchirmerTrofimov2004,TrofimovADCISR2006,Hodecker19polII} two-photon absorption cross sections,\cite{Knippenberg12Calculations} and resonant inelastic X-ray scattering (RIXS) spectra.\cite{Rehn17Resonant} Scheurer \textit{et al.}~\cite{ScheurerADCISR2020} extended the ADC/ISR approach to excited-state polarizabilities and applied it to selected molecular systems.

For systems containing heavy elements, reliable polarizabilities require a proper relativistic treatment together with an accurate description of electron correlation. The two effects are strongly coupled and not simply additive,\cite{Cheng2025group12} so they should be treated on an equal footing within one theoretical framework. Analytical response properties are, however, available for only a few relativistic wave function-based methods, although relativistic linear and nonlinear response theories have developed considerably in recent years. Yuan \textit{et al.} implemented relativistic linear and quadratic response CCSD for the calculation of polarizabilities, optical rotations, hyperpolarizabilities, and two-photon absorption cross sections.~\cite{YuanGPULRCC2024,YuanQRCC2023,YuanQRCC2025} We have recently developed a density-fitted implementation of restricted Hartree--Fock-based CCSD linear response theory using the spin-free exact two-component (SFX2C-1e) Hamiltonian, which considerably improved the efficiency of relativistic response calculations.~\cite{ChakrabortySFX2C2025} We have also reported four- and two-component CCSD linear response implementations, in which the computational cost is significantly reduced by the use of perturbation-sensitive natural spinors and the Cholesky decomposition of two-electron integrals.~\cite{ChakrabortyFourComponentLRCC2025,ChakrabortyX2CCholesky2026}

Although ground-state polarizabilities have been studied extensively using a variety of electronic structure methods, excited-state polarizabilities have received much less attention, even within the nonrelativistic framework.\cite{StantonMany93, Stanton94Analytic, Nanda18, StantonAnalytic94, stanton1995analytic, StantonManybodyII95, Rozyczko97Correlated, NandaStatic16, Stanton96Thefirst, JONSSON1997201, Jansik04Calculations, Jonsson96Response, Hattig98Static} The situation is even more limited in relativistic quantum chemistry, where analytical response theory for molecular properties is still at an early stage of development. To the best of our knowledge, no relativistic wave function-based implementation of analytical linear response theory is currently available for the calculation of frequency-dependent dipole polarizabilities of excited states. Within the relativistic ADC framework, the developments so far have been largely confined to excitation energies, ionization potentials, electron affinities, and first-order properties such as transition and excited-state dipole moments.\cite{Pernpointner14rel, Pernpointner16four, Pernpointner04oneparticle, Pernpointner04oneparticleII, pernpointner2010four, PERNPOINTNER2005423, Pernpointner12strong, PERNPOINTNER201239, Chakraborty2025adc3, Mandal26dipadc, Chakraborty26lowcostadc, Chamoli2026cvsadc} In this work, we present the first implementation of relativistic linear response theory within the four-component ADC/ISR framework for the calculation of frequency-dependent electric dipole polarizabilities. The formulation is applicable to both ground and excited states and has been implemented at the ADC(2) and ADC(3/2) levels.

\section{Theory}

\subsection{Relativistic Algebraic Diagrammatic Construction Scheme}
The ADC scheme for the polarization propagator was originally derived from many-body Green's function theory.\cite{schirmer1982beyond,schirmer2018many} The spectral representation of the polarization propagator is given by
\begin{align}
\Pi_{pq,rs}(\omega)
&=
\sum_{n \ne 0}
\frac{
\langle \psi_0 | a_q^\dagger a_p | \psi_n \rangle
\langle \psi_n | a_r^\dagger a_s | \psi_0 \rangle
}{
\omega + E_0 - E_n
}
+ \nonumber \\
&\sum_{n \ne 0}
\frac{
\langle \psi_0 | a_r^\dagger a_s | \psi_n \rangle
\langle \psi_n | a_q^\dagger a_p | \psi_0 \rangle
}{
-\omega + E_0 - E_n
}
\label{eq:pp}
\end{align}
where the first and second terms are denoted as $\Pi^+_{pq,rs}(\omega)$ and $\Pi^-_{pq,rs}(\omega)$, respectively. The sum-over-states (SOS) expression in Eq.~\ref{eq:pp} has poles at the excitation energies $\omega = E_n - E_0$. Since $\Pi^-_{pq,rs}(\omega) = \Pi^+_{sr,qp}(-\omega)$, it is sufficient to consider the $\Pi^+(\omega)$ part, which can be written in the compact diagonal form
\begin{align}
\bm \Pi(\omega) = \textbf{x}^{\dagger}(\omega \textbf{I}-\bm\Omega)^{-1} \textbf{x}
\label{eq:compact_pp_x}
\end{align}
where $\bm\Omega$ is the diagonal matrix of vertical excitation energies, $\Omega_{mn} = (E_n - E_0)\delta_{mn} = \omega_n \delta_{mn}$, and $\textbf{x}$ contains the spectroscopic amplitudes $x_{n,pq} = \langle \psi_n | a_p^\dagger a_q | \psi_0 \rangle$. In the ADC approach, the same quantity is instead written in the non-diagonal form
\begin{align}
\bm \Pi(\omega) = \textbf{f}^{\dagger}(\omega \textbf{I}-\textbf{M})^{-1}\textbf{f}
\label{eq:compact_pp_adc}
\end{align}
where $\textbf{M}$ is the ADC secular matrix and $\textbf{f}$ contains the effective transition moments. Both $\textbf{M}$ and $\textbf{f}$ are expanded in orders of perturbation theory,
\begin{align}
    \mathbf{M} &= \textbf{M}^{(0)} + \textbf{M}^{(1)} + \textbf{M}^{(2)} + \cdots + \textbf{M}^{(N)} \\
    \mathbf{f} &= \textbf{f}^{(0)} + \textbf{f}^{(1)} + \textbf{f}^{(2)} + \cdots + \textbf{f}^{(N)} 
\end{align}
and the ADC($N$) scheme is obtained by retaining all the terms required for a consistent description of $\Pi(\omega)$ through $N$th order. In this propagator-based derivation, the basis in which $\textbf{M}$ is represented is not known explicitly. This is sufficient for the calculation of excitation energies and spectroscopic amplitudes, but the excited-state wave functions are not directly accessible. An alternative derivation of the ADC schemes is provided by the intermediate state representation (ISR).\cite{schirmer1991closed,SchirmerTrofimov2004} In this approach, one starts from the correlated excited states, which are generated by applying physical excitation operators to the correlated relativistic ground state $|\Psi_0\rangle$,
\begin{align}
    |\Psi_J^{0}\rangle = \hat{C}_J |\Psi_0 \rangle
\end{align}
where
\begin{align}
    \hat{C}_{J} &\in \left\{ \hat{a}_a^{\dagger}\hat{a}_i ; \; \hat{a}_a^{\dagger}\hat{a}_b^{\dagger}\hat{a}_j\hat{a}_i , \; a<b, \; i<j ; \; \ldots \right\}
\end{align}
Here, $i, j, \ldots$ and $a, b, \ldots$ denote the occupied and virtual spinors, respectively. The correlated excited states $\{|\Psi_J^{0}\rangle\}$ are, in general, not orthogonal. An orthonormal set of intermediate states $\{|\tilde{\Psi}_J\rangle\}$ is therefore constructed in two steps. First, the states of a given excitation class are orthogonalized to all states of the lower excitation classes by Gram--Schmidt orthogonalization. The resulting states are then symmetrically orthonormalized within each excitation class. The elements of the ADC secular matrix in the ISR basis are given by
\begin{equation}
M_{IJ} = \langle \tilde{\Psi}_{I}| \hat{H}^{4c}-E_0|\tilde{\Psi}_{J}\rangle ,
\end{equation}
where $\hat{H}^{4c}$ is the four-component Dirac--Coulomb (DC) Hamiltonian\cite{DyallFaegri2007} within the no-pair approximation,
\begin{equation}
\hat{H}^{4c} = \sum_{pq} h_{pq}\,\hat{a}_p^{\dagger}\hat{a}_q + \frac{1}{4}\sum_{pqrs}\langle pq||rs\rangle\,\hat{a}_p^{\dagger}\hat{a}_q^{\dagger}\hat{a}_s\hat{a}_r ,
\label{eq:H4c}
\end{equation}
where $h_{pq}$ are the matrix elements of the one-electron Dirac operator
\begin{equation}
\hat{h}_{D} = c\,\bm{\alpha}\cdot\mathbf{p} + (\beta - \mathbb{I}_4)\,m_e c^2 + \hat{V}_{\mathrm{nuc}} ,
\end{equation}
and $\langle pq||rs\rangle$ are the antisymmetrized two-electron Coulomb integrals. Here, $\bm{\alpha}$ and $\beta$ are the Dirac matrices, $\mathbb{I}_4$ is the $4\times4$ identity matrix, which shifts the energy scale to the electronic rest mass, and $\hat{V}_{\mathrm{nuc}}$ is the nuclear potential. The spinor indices in Eq.~\ref{eq:H4c} run over the positive-energy (electronic) spinors only, which corresponds to the no-pair approximation. $E_0$ is the ground-state energy. Since the intermediate states are known explicitly, the excited-state wave functions can be constructed from the ADC eigenvectors as
\begin{equation}
|\Psi_{n}^{ex}\rangle = \sum_{I} Y_{In}|\tilde{\Psi}_{I}\rangle ,
\end{equation}
where the expansion coefficients $Y_{In}$ are obtained from the Hermitian ADC eigenvalue problem
\begin{align}
    \mathbf{M} \mathbf{Y} = \mathbf{Y} \bm \Omega, \quad \bm Y^\dagger \bm Y = \textbf{I}
    \label{eq:adc_ev_probelm}
\end{align}
where $\bm{\Omega}$ is the diagonal matrix of excitation energies $\omega_n$ and $\textbf{Y}$ contains the corresponding eigenvectors $\{Y_n\}$. The eigenvalue problem in Eq.~\ref{eq:adc_ev_probelm} is solved iteratively using the Davidson algorithm.\cite{Davidson1975} Further details of the relativistic ADC theory can be found in Refs.~\citenum{Pernpointner04oneparticle,Pernpointner14rel,Pernpointner16four,Chakraborty2025adc3,Chakraborty26lowcostadc,Mandal26dipadc,Chamoli2026cvsadc}.

\subsection{ISR for One-particle General Operator}
Since the ISR provides an explicit representation of the excited states, excited-state and transition properties can be obtained directly as matrix elements in the ISR basis.\cite{SchirmerTrofimov2004,dreuw2015algebraic} In analogy to the ADC secular matrix, which represents the shifted Hamiltonian $\hat{H}-E_0$, a general one-particle operator $\hat{d}$ is represented in the ISR basis by the shifted matrix
\begin{align}
    B_{IJ}(\hat{d}) =
\langle \tilde{\Psi}_I | \hat{d} | \tilde{\Psi}_J \rangle
- \delta_{IJ}
\langle \Psi_0 | \hat{d} | \Psi_0 \rangle
\end{align}
in which the ground-state expectation value of the operator is subtracted from the diagonal. For transitions from the ground state, the corresponding modified transition moments are given by
\begin{align}
    F_I(\hat{d}) =
\langle \tilde{\Psi}_I | \hat{d} | \Psi_0 \rangle
\end{align}
Like the ADC secular matrix, $\mathbf{B}$ and $\mathbf{F}$ are expanded in orders of perturbation theory,
\begin{align}
\mathbf{B} &= \mathbf{B}^{(0)} + \mathbf{B}^{(1)} + \mathbf{B}^{(2)} + \mathbf{B}^{(3)} + \cdots \\
\mathbf{F} &= \mathbf{F}^{(0)} + \mathbf{F}^{(1)} + \mathbf{F}^{(2)} + \mathbf{F}^{(3)} + \cdots
\label{eq:isr_expansion}
\end{align}
In the second-order ISR [ISR(2)], the intermediate-state space consists of the single (p-h) and double (2p-2h) excitation classes, and the individual blocks are truncated as
\begin{align}
\mathbf{B} &=
\begin{pmatrix}
\mathbf{B}_{11}^{(0)} + \mathbf{B}_{11}^{(1)} + \mathbf{B}_{11}^{(2)} & \mathbf{B}_{12}^{(1)} \\
\mathbf{B}_{21}^{(1)} & \mathbf{B}_{22}^{(0)}
\end{pmatrix}, \\
\mathbf{F} &=
\begin{pmatrix}
\mathbf{F}_{1}^{(0)} + \mathbf{F}_{1}^{(1)} + \mathbf{F}_{1}^{(2)} \\
\mathbf{F}_{2}^{(1)}
\end{pmatrix},
\label{eq:isr2_blocks}
\end{align}
where the subscripts 1 and 2 refer to the p-h and 2p-2h blocks, respectively. A consistent third-order treatment of the properties requires the ISR operator matrices through third order. Such a consistent ADC(3)/ISR(3) scheme has been derived and implemented only recently in the nonrelativistic framework,\cite{Maier2023adc3isr} and it is computationally more demanding than the second-order ISR.\cite{Chakraborty2025adc3} Moreover, the nonrelativistic benchmarks of Maier \textit{et al.} showed that excited-state dipole moments, ground-state dipole polarizabilities, and first-order hyperpolarizabilities are obtained with similar accuracy at the ADC(3) and ADC(3/2) levels.\cite{Maier2023adc3isr} In this work, we therefore use the mixed ADC(3/2) approach,\cite{SchirmerTrofimov2004,TrofimovADCISR2006} in which the third-order ADC secular matrix is combined with the second-order ISR operator matrices of Eq.~\ref{eq:isr2_blocks}. This choice is particularly useful in the relativistic case, where four-component calculations are already considerably more expensive than their nonrelativistic counterparts.
The one-particle transition density matrix between the ground state and the excited state $|\Psi_n\rangle$ can be written in terms of the ADC eigenvectors as
\begin{align}
\rho^{0\rightarrow n}_{pq}
&=
\langle \Psi_n | \hat{a}_p^\dagger \hat{a}_q | \Psi_0 \rangle \nonumber \\
&=
\sum_J Y_{Jn}^*
\langle \tilde{\Psi}_J | \hat{a}_p^\dagger \hat{a}_q | \Psi_0 \rangle
= \mathbf{Y}_n^\dagger \mathbf{f}_{pq}
\label{eq:transition_density}
\end{align}
where $\mathbf{f}_{pq}$ is the vector of modified transition moments of the operator $\hat{a}_p^\dagger \hat{a}_q$. Similarly, the transition density matrix between two excited states $|\Psi_n\rangle$ and $|\Psi_m\rangle$ is given by
\begin{align}
    \rho^{n\rightarrow m}_{pq}
&=
\langle \Psi_n | \hat{a}_p^\dagger \hat{a}_q | \Psi_m \rangle \nonumber \\
&=
\sum_{IJ} Y_{In}^*
\langle \tilde{\Psi}_I | \hat{a}_p^\dagger \hat{a}_q | \tilde{\Psi}_J \rangle Y_{Jm}
=  \mathbf{Y}_n^\dagger \mathbf{g}_{pq} \mathbf{Y}_m
\label{eq:s2s_density}
\end{align}

where $\mathbf{g}_{pq}$ is the ISR matrix of $\hat{a}_p^\dagger \hat{a}_q$ without the ground-state shift. The transition moment of $\hat{d}$ between the ground state and the excited state $|\Psi_n\rangle$ can then be evaluated directly from the modified transition moments, 
\begin{align}
    T_{0 \to n} = \sum_I Y_{In}^\ast F_I  = \mathbf{Y}_n^\dagger \mathbf{F}
\end{align}
or, equivalently, by contracting the transition density matrix in Eq.~\ref{eq:transition_density} with the matrix elements $d_{pq}$ of the operator, 
\begin{align}
    T_{0 \to n} = \langle \Psi_n | \hat{d} | \Psi_0 \rangle
= \sum_{pq} d_{pq} \, \rho^{0 \to n}_{pq}
\end{align}
In the same way, the excited-state expectation value of $\hat{d}$, for example the excited-state dipole moment, is obtained as 
\begin{align}
    D_n = \langle \Psi_n | \hat{d} | \Psi_n \rangle
= \sum_{pq} d_{pq} \, \rho^n_{pq}
\end{align}
where $\rho^{n}_{pq} \equiv \rho^{n\rightarrow n}_{pq}$ is the excited-state density matrix obtained from Eq.~\ref{eq:s2s_density} with $m=n$.

\subsection{Linear Response Function in the ADC Framework}
A detailed derivation of the linear response function within the ADC framework can be found in the original work of Trofimov \textit{et al.};\cite{TrofimovADCISR2006} here, we only present the key equations. The spectral representation of the linear response function for two operators $\hat{O}$ and $\hat{V}$ is given by
\begin{align}
\langle\langle \hat{O}; \hat{V}\rangle \rangle_\omega
&= \sum_{n \neq 0} \Bigg[
\frac{\langle \Psi_0 | \hat{O} | \Psi_n \rangle \langle \Psi_n | \hat{V} | \Psi_0 \rangle}
{\omega - E_n + E_0 + i\eta} \nonumber \\
&\quad -
\frac{\langle \Psi_0 | \hat{V} | \Psi_n \rangle \langle \Psi_n | \hat{O} | \Psi_0 \rangle}
{\omega + E_n - E_0 + i\eta}
\Bigg] ,
\label{eq:resp_func_pp}
\end{align}
which has the same structure as the spectral representation of the polarization propagator in Eq.~\ref{eq:pp}. In terms of the ADC secular matrix $\mathbf{M}$ and the modified transition moments $\mathbf{F}$, the response function can be written as
\begin{align}
\langle\langle \hat{O}; \hat{V}\rangle \rangle_\omega = \mathbf{F}^\dagger(\hat{O}) (\omega - \mathbf{M})^{-1} \mathbf{F}(\hat{V}) \nonumber \\
- \mathbf{F}^\dagger(\hat{V}) (\omega + \mathbf{M})^{-1} \mathbf{F}(\hat{O}) \, .
\end{align}
For $\hat{O} = \hat{\mu}_A$ and $\hat{V} = -\hat{\mu}_B$, where $\hat{\mu}_A$ and $\hat{\mu}_B$ are Cartesian components of the electric dipole operator, the response function gives the dipole polarizability,
\begin{align}
\alpha_{AB}(\omega) = \mathbf{F}^\dagger(\hat{\mu}_A) (\mathbf{M} - \omega)^{-1} \mathbf{F}(\hat{\mu}_B) \nonumber \\
+ \mathbf{F}^\dagger(\hat{\mu}_B) (\mathbf{M} + \omega)^{-1} \mathbf{F}(\hat{\mu}_A) \, .
\end{align}
In the static limit, the two terms are complex conjugates of each other, and the polarizability reduces to
\begin{align}
\alpha_{AB}(0) = 2\, \mathrm{Re} \left[ \mathbf{F}^\dagger(\hat{\mu}_A) \mathbf{M}^{-1} \mathbf{F}(\hat{\mu}_B) \right] .
\end{align}
The finite lifetime of the excited states can be taken into account by introducing a damping parameter $\gamma$.\cite{Norman2001damped,Fransson2017cpp} The corresponding sum-over-states (SOS) expression for the ground-state polarizability is
\begin{align}
\alpha_{AB}^0(\omega)
&= \sum_{n \neq 0} \Bigg[
\frac{\langle \Psi_0 | \hat{\mu}_A | \Psi_n \rangle \langle \Psi_n | \hat{\mu}_B | \Psi_0 \rangle}
{\omega_n - \omega - i\gamma} \nonumber \\
&\quad +
\frac{\langle \Psi_0 | \hat{\mu}_B | \Psi_n \rangle \langle \Psi_n | \hat{\mu}_A | \Psi_0 \rangle}
{\omega_n + \omega + i\gamma}
\Bigg] .
\label{eq:sos_alpha}
\end{align}
The transition dipole moments in Eq.~\ref{eq:sos_alpha} are written in the ISR basis as
\begin{align}
\langle \Psi_n | \hat{\mu}_A | \Psi_0 \rangle &= \sum_I Y_{In}^\ast \langle \tilde{\Psi}_I | \hat{\mu}_A | \Psi_0 \rangle \nonumber \\
&= \sum_I Y_{In}^\ast F_I (\hat{\mu}_A) = \mathbf{Y}_n^\dagger \mathbf{F}(\hat{\mu}_A) ,
\label{eq:isr_tdm}
\end{align}
and inserting Eq.~\ref{eq:isr_tdm} into Eq.~\ref{eq:sos_alpha} gives
\begin{align}
\alpha_{AB}^0(\omega) = \sum_{n \neq 0} \Bigg[ \frac{\mathbf{F}^\dagger (\hat{\mu}_A) \mathbf{Y}_n \mathbf{Y}_n^\dagger \mathbf{F} (\hat{\mu}_B)}{\omega_n - \omega - i\gamma} \nonumber \\ + \frac{\mathbf{F}^\dagger (\hat{\mu}_B) \mathbf{Y}_n \mathbf{Y}_n^\dagger \mathbf{F} (\hat{\mu}_A)}{\omega_n + \omega + i\gamma} \Bigg] .
\label{eq:alpha_isr_with_summ}
\end{align}
The explicit summation over states in Eq.~\ref{eq:alpha_isr_with_summ} can be removed using the spectral resolution of the ADC matrix,
\begin{align}
\sum_{n \neq 0} \frac{\mathbf{Y}_n \mathbf{Y}_n^\dagger}{\omega_n - z} = \mathbf{Y}(\bm{\Omega} - z)^{-1}\mathbf{Y}^\dagger = (\mathbf{M} - z)^{-1} ,
\label{eq:summation_remover}
\end{align}
which holds for any complex number $z$ that is not an eigenvalue of $\mathbf{M}$. Using $z = \omega + i\gamma$ and $z = -\omega - i\gamma$ for the two terms, the ground-state polarizability in the ISR formulation becomes\cite{TrofimovADCISR2006,Fransson2017cpp}
\begin{align}
\alpha_{AB}^0(\omega) &= \mathbf{F}^\dagger(\hat{\mu}_A)(\mathbf{M} - \omega - i\gamma)^{-1}\mathbf{F}(\hat{\mu}_B) \nonumber \\
& + \mathbf{F}^\dagger(\hat{\mu}_B)(\mathbf{M} + \omega + i\gamma)^{-1}\mathbf{F}(\hat{\mu}_A) \; .
\label{eq:alpha_gs_isr}
\end{align}
The SOS expression for the polarizability of an excited state $|\Psi_f\rangle$ is
\begin{align}
\alpha_{AB}^f(\omega)
&= \sum_{n \neq f} \Bigg[
\frac{\langle \Psi_f | \hat{\mu}_A | \Psi_n \rangle \langle \Psi_n | \hat{\mu}_B | \Psi_f \rangle}
{\omega_n - \omega_f - \omega - i\gamma} \nonumber \\
&\quad +
\frac{\langle \Psi_f | \hat{\mu}_B | \Psi_n \rangle \langle \Psi_n | \hat{\mu}_A | \Psi_f \rangle}
{\omega_n - \omega_f + \omega + i\gamma}
\Bigg] ,
\label{eq:sos_alpha_es}
\end{align}
where the summation runs over all states except $f$, including the ground state with $\omega_0 = 0$. Two points need to be considered in the ISR formulation of Eq.~\ref{eq:sos_alpha_es}.\cite{ScheurerADCISR2020} First, the state $f$ has to be excluded from the summation. This is achieved by shifting the ADC matrix by $\omega_f$ and removing the contribution of the $f$th state from the ISR operator matrix,
\begin{align}
\mathbf{M}_f &= \mathbf{M} - \omega_f \mathbf{I} - \omega_f \mathbf{Y}_f \mathbf{Y}_f^\dagger, \\
\mathbf{B}_f(\hat{\mu}) &= \mathbf{B}(\hat{\mu}) - \left[ \mathbf{Y}_f^\dagger \mathbf{B}(\hat{\mu}) \mathbf{Y}_f \right] \mathbf{Y}_f \mathbf{Y}_f^\dagger .
\label{eq:projected_MB}
\end{align}
With this definition, the vector $\mathbf{B}_f(\hat{\mu})\mathbf{Y}_f$ has no component along $\mathbf{Y}_f$, so that the $n=f$ term does not contribute. The eigenvalues of $\mathbf{M}_f$ for all other states are $\omega_n - \omega_f$, while the additional projector term moves the eigenvalue of state $f$ away from zero and keeps $\mathbf{M}_f$ non-singular in the static limit. These matrices replace $\mathbf{M}$ and $\mathbf{B}$ in the excited-state response function. Second, the $n=0$ term couples the excited state to the ground state and gives two additional contributions,
\begin{align}
\Delta_{AB}^{n=0}
&= \frac{\mathbf{Y}_f^\dagger \mathbf{F}(\hat{\mu}_A)\mathbf{F}^\dagger(\hat{\mu}_B)\mathbf{Y}_f}
{-\omega_f - \omega - i\gamma} \nonumber \\
&\quad +
\frac{\mathbf{Y}_f^\dagger \mathbf{F}(\hat{\mu}_B)\mathbf{F}^\dagger(\hat{\mu}_A)\mathbf{Y}_f}
{-\omega_f + \omega + i\gamma} \, .
\label{eq:gs_constri_delta}
\end{align}
Collecting all contributions, the excited-state polarizability can be written as
\begin{align}
\alpha_{AB}^f(\omega)
&= \sum_{\substack{n \neq f \\ n \neq 0}} \Bigg[
\frac{\mathbf{Y}_f^\dagger \mathbf{B}_f(\hat{\mu}_A)\mathbf{Y}_n \mathbf{Y}_n^\dagger \mathbf{B}_f(\hat{\mu}_B)\mathbf{Y}_f}
{\omega_n - \omega_f - \omega - i\gamma} \nonumber \\
&\quad +
\frac{\mathbf{Y}_f^\dagger \mathbf{B}_f(\hat{\mu}_B)\mathbf{Y}_n \mathbf{Y}_n^\dagger \mathbf{B}_f(\hat{\mu}_A)\mathbf{Y}_f}
{\omega_n - \omega_f + \omega + i\gamma}
\Bigg] \nonumber \\
&\quad + \Delta_{AB}^{n=0} \, .
\label{eq:alpha_es_sum}
\end{align}
Since $\mathbf{B}_f(\hat{\mu})\mathbf{Y}_f$ is orthogonal to $\mathbf{Y}_f$, the relation in Eq.~\ref{eq:summation_remover} can be applied to the shifted matrix $\mathbf{M}_f$, and the summation over the excited states is replaced by the inverse of $\mathbf{M}_f$,
\begin{align}
\alpha_{AB}^f(\omega)
={}& \mathbf{Y}_f^\dagger \mathbf{B}_f(\hat{\mu}_A)
(\mathbf{M}_f - \omega - i\gamma)^{-1} \nonumber \\
&\times \mathbf{B}_f(\hat{\mu}_B) \mathbf{Y}_f \nonumber \\
&+ \mathbf{Y}_f^\dagger \mathbf{B}_f(\hat{\mu}_B)
(\mathbf{M}_f + \omega + i\gamma)^{-1} \nonumber \\
&\times \mathbf{B}_f(\hat{\mu}_A) \mathbf{Y}_f
+ \Delta_{AB}^{n=0} \, .
\label{eq:alpha_es_inverse}
\end{align}

To avoid the explicit inversion of large matrices, the problem is reformulated as a system of linear equations,\cite{TrofimovADCISR2006,ScheurerADCISR2020}
\begin{equation}
(\mathbf{M} - \omega - i\gamma)\mathbf{x} = \mathcal{R},
\end{equation}
where $\mathcal{R}$ is a general right-hand side and $\mathbf{x}$ is the corresponding response vector. These equations are solved iteratively, and no direct matrix inversion is required. For the ground-state polarizability, the right-hand side is $\mathcal{R} = \mathbf{F}(\hat{\mu})$. For the excited-state polarizability, $\mathbf{M}$ is replaced by the state-specific matrix $\mathbf{M}_f$ and the right-hand side by $\mathbf{B}_f(\hat{\mu})\mathbf{Y}_f$. Since Eq.~\ref{eq:alpha_es_inverse} contains both $+\omega$ and $-\omega$, two sets of response equations are solved for each perturbation,
\begin{equation}
(\mathbf{M}_f \mp \omega \mp i\gamma)\,\mathbf{x}_f^{\pm}(\hat{\mu}) = \mathbf{B}_f(\hat{\mu})\mathbf{Y}_f ,
\label{eq:es_response_eq}
\end{equation}
where $\mathbf{x}_f^{\pm}(\hat{\mu})$ are the response vectors associated with the perturbation $\hat{\mu}$. Substituting them into Eq.~\ref{eq:alpha_es_inverse} gives the working expression
\begin{align}
\alpha_{AB}^f(\omega)
&= \mathbf{Y}_f^\dagger \mathbf{B}_f(\hat{\mu}_A)\mathbf{x}_f^{+}(\hat{\mu}_B)
\nonumber \\
&\quad + \mathbf{Y}_f^\dagger \mathbf{B}_f(\hat{\mu}_B)\mathbf{x}_f^{-}(\hat{\mu}_A)
+ \Delta_{AB}^{n=0} ,
\end{align}
where $\Delta_{AB}^{n=0}$ is the ground-state contribution given in Eq.~\ref{eq:gs_constri_delta}.


\section{Computational Details}
The 4c-ADC linear-response method described above has been implemented in the
BAGH program package,\cite{dutta2023bagh} with PySCF\cite{pyscf2020, Qiming2015, Qiming2018} used as the
interface. All calculations have been
performed using the s-aug-dyall.v2z basis set\cite{Dyall2016light,Dyall2006p,Dyall2007d4,Dyall2004d5,DyallGomes2010d5} in conjunction with the frozen
core approximation. Virtual spinors with energies above 5~a.u.\ have been
discarded from the correlation treatment, owing to the high computational
demand of four-component relativistic calculations. For the finite-field CCSD
calculations, a field strength of 0.001~a.u.\ has been employed. The external
field is switched on only after the DHF step, so that
its effect enters exclusively at the correlation level and the DHF spinors
remain unrelaxed with respect to the perturbation.

\section{Results and Discussion}
\subsection{Ground State Polarizability}

\begin{figure*}[tbp]
\centering
    \begin{subfigure}{0.45\textwidth} 
        \includegraphics[width=\linewidth]{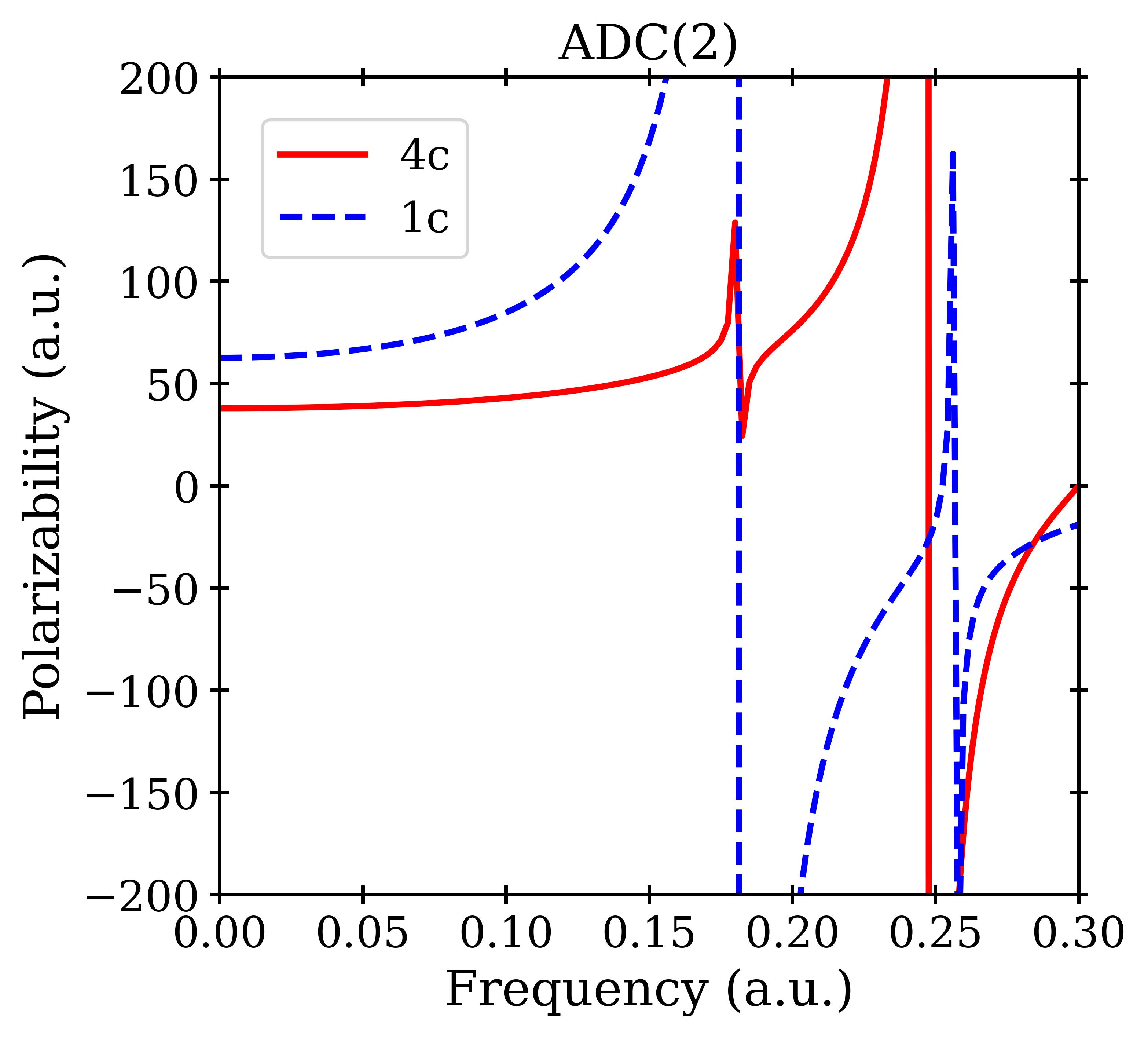} 
        \caption{}
        \label{fig:sub1}
    \end{subfigure}
    \begin{subfigure}{0.45\textwidth} 
        \includegraphics[width=\linewidth]{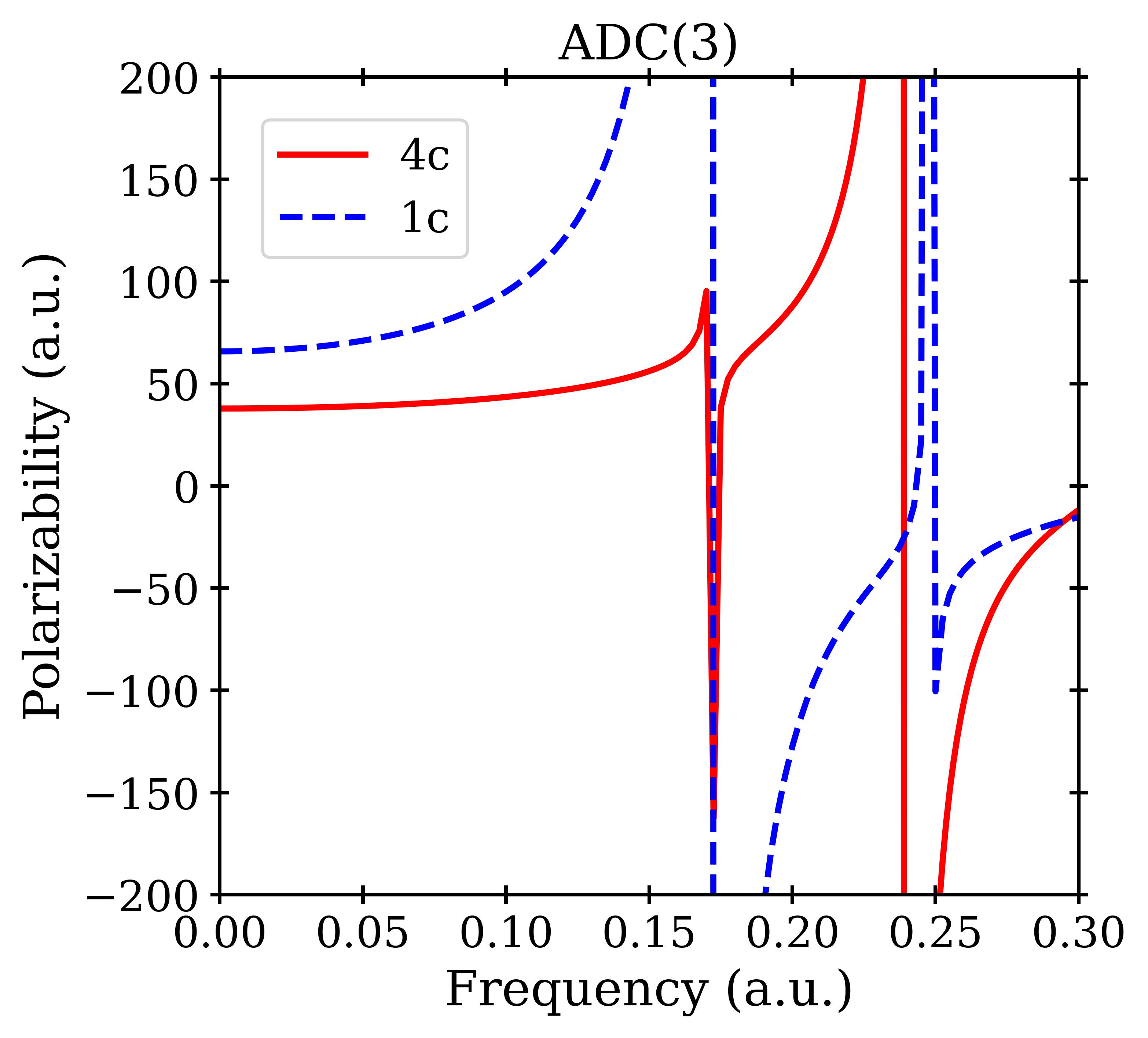} 
        \caption{}
        \label{fig:sub1b}
    \end{subfigure}
    
    \caption{\label{fig:hg_rel_vs_nonrel} Ground state polarizability spectrum of Hg atom using (a) 4c-ADC(2) and (b) 4c-ADC(3/2).}
\end{figure*}

We begin our discussion with the ground-state dynamic polarizability spectrum of the Hg atom in the frequency range 0--0.3~a.u. An accurate prediction of the dynamic polarizability of heavy Group IIB atoms requires a proper treatment of relativistic effects, and several studies have addressed this problem using relativistic coupled-cluster methods based on the four-component (4c), exact two-component (X2C), spin-free X2C (SF-X2C), and X2C-AMF/X2C-MP Hamiltonians.\cite{YuanGPULRCC2024,Cheng2025group12,ChakrabortySFX2C2025,ChakrabortyFourComponentLRCC2025,ChakrabortyX2CCholesky2026} Motivated by these benchmark studies, we have assessed the performance of the 4c linear-response ADC framework for frequency-dependent polarizabilities. Figure~\ref{fig:hg_rel_vs_nonrel} shows the ground-state dynamic polarizability spectrum of Hg obtained at the ADC(2) and ADC(3/2) levels using the four-component Dirac--Coulomb Hamiltonian and the standard non-relativistic Hamiltonian, referred to as 4c and 1c, respectively.

Both the 1c and 4c spectra show two prominent poles in this frequency range, but their physical origin is quite different. In the non-relativistic spectrum, the first pole arises from the spin-allowed $^1S_0 \rightarrow {}^1P_1$ excitation. In the relativistic spectrum, on the other hand, the first pole corresponds to the $^1S_0 \rightarrow {}^3P_1$ transition, which is spin-forbidden in the non-relativistic limit and gains a small intensity through spin--orbit coupling. This pole is absent in the 1c calculation, because a spin-free framework cannot describe spin-forbidden transitions that borrow intensity through relativistic effects. The widths of the first poles are also very different. The non-relativistic pole is much broader, whereas the relativistic one is extremely narrow. This reflects the small oscillator strength of the spin--orbit-induced $^1S_0 \rightarrow {}^3P_1$ transition compared with that of the spin-allowed excitation responsible for the first non-relativistic pole.

The second pole in the relativistic spectrum corresponds to the spin-allowed $^1S_0 \rightarrow {}^1P_1$ transition. As expected for a strongly allowed excitation, it is much broader than the preceding spin-forbidden pole. The non-relativistic spectrum also shows a second pole close to this relativistic feature, which can be attributed to a higher-lying $^1S_0 \rightarrow {}^1P_1$ excitation. The pole positions give further insight into the role of relativistic effects in the electronic structure of Hg. In the 0--0.3~a.u. range, the relativistic spectrum contains only one spin-allowed $^1S_0 \rightarrow {}^1P_1$ transition, located near 0.25~a.u., whereas the corresponding transition in the non-relativistic spectrum appears as the first pole at a much lower frequency, around 0.17~a.u. The non-relativistic description therefore fails both qualitatively and quantitatively, as it misses the spin--orbit-induced $^1S_0 \rightarrow {}^3P_1$ transition altogether and underestimates the $^1S_0 \rightarrow {}^1P_1$ excitation energy by about 0.08~a.u. The missing pole is a spin--orbit effect, while the large shift of the $^1P_1$ pole to higher energy is mainly a scalar relativistic effect, arising from the relativistic contraction and stabilization of the Hg $6s$ orbital. Both effects must therefore be included for an accurate description of the excitation spectrum and, consequently, of the frequency-dependent polarizability of heavy atoms such as Hg.
Figure~\ref{fig:hg_rel_vs_nonrel} also shows that the ADC(2) and ADC(3/2) spectra are very similar. The positions and shapes of the poles obtained with the two methods differ only marginally over the whole frequency range. This can be attributed to the predominantly single-excitation character of the low-lying valence excited states of Hg, which have only a small contribution from double excitations. The higher-order correlation terms included in ADC(3/2) therefore give only small corrections to the excitation energies and transition strengths, and the resulting spectrum remains close to that obtained at the ADC(2) level.

\begin{table}[tbp]
\caption{Ground-state isotropic polarizabilities ($\alpha_{\mathrm{iso}}$, a.u.) of hydrogen halides (HX, X = F, Cl, Br, I).}
\footnotesize
\setlength{\tabcolsep}{3pt}
\begin{tabular*}{\columnwidth}{@{\extracolsep{\fill}}lcccc@{}}
\dtoprule
Molecule & ADC(2) & ADC(3/2) & CCSD & Expt.\cite{HOHM2013282} \\
\midrule
HF  & 5.36  & 5.02  & 5.05  & 5.60 $\pm$ 0.10 \\
HCl & 16.20 & 16.16 & 16.09 & 17.39 $\pm$ 0.20 \\
HBr & 22.49 & 22.35 & 22.25 & 23.74 $\pm$ 0.50 \\
HI  & 35.09 & 35.07 & 34.83 & 35.30 $\pm$ 0.50 \\
\dbottomrule
\end{tabular*}
\label{tab:hx_ground}
\end{table}
Table~\ref{tab:hx_ground} presents the static isotropic polarizabilities of the hydrogen halides HX (X = F, Cl, Br, I) computed at the ADC(2), ADC(3/2), and CCSD levels, together with the experimental values. All three methods reproduce the monotonic increase in polarizability from HF to HI, which follows the increasing size and polarizability of the halogen atom down Group 17. The three methods also agree closely with each other, and for every molecule the computed values lie within 0.35~a.u. of one another. ADC(3/2) is consistently slightly lower than ADC(2) and very close to CCSD, with deviations of only 0.03--0.24~a.u. The third-order correction is small, but it brings the ADC results closer to CCSD.

Compared with experiment, all three methods underestimate the polarizability for the whole series, and the agreement improves down the group in relative terms. For HF, ADC(3/2) and CCSD lie about 0.55~a.u. (10\%) below the experimental value of 5.60~a.u., and ADC(2) lies 0.24~a.u. below it. For HCl and HBr, the computed values are lower than the experimental values by 1.2--1.5~a.u. (5--8\%), which is outside the experimental uncertainty. Only for HI do all three methods fall within the experimental error bar, with deviations of 0.2--0.5~a.u. (about 1\%). ADC(2) is in fact the closest to experiment for all four molecules. Since both ADC(3/2) and CCSD lower the polarizability relative to ADC(2), and thus move it away from experiment, the better agreement of ADC(2) is most likely due to a fortuitous cancellation of errors. The remaining underestimation is probably related to the limited basis set and the neglect of vibrational contributions. For the hydrogen halides, ADC(3/2) thus reproduces the CCSD polarizabilities closely at a lower computational cost.

\begin{figure*}[tbp]
\centering
    \begin{subfigure}{0.32\textwidth} 
        \includegraphics[width=\linewidth]{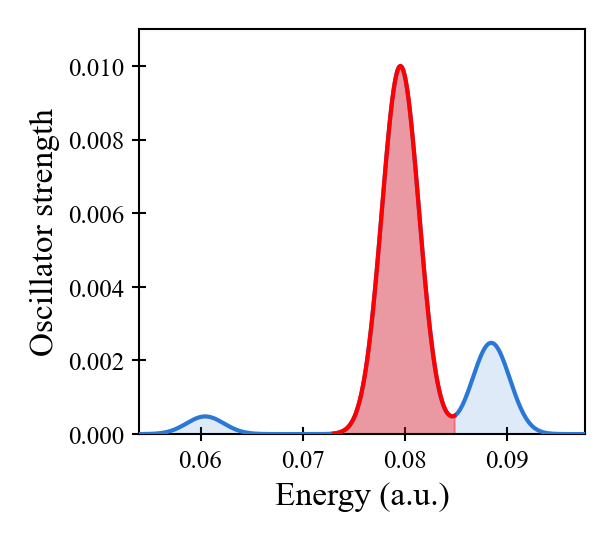} 
        \caption{}
    \end{subfigure}
    \begin{subfigure}{0.32\textwidth} 
        \includegraphics[width=\linewidth]{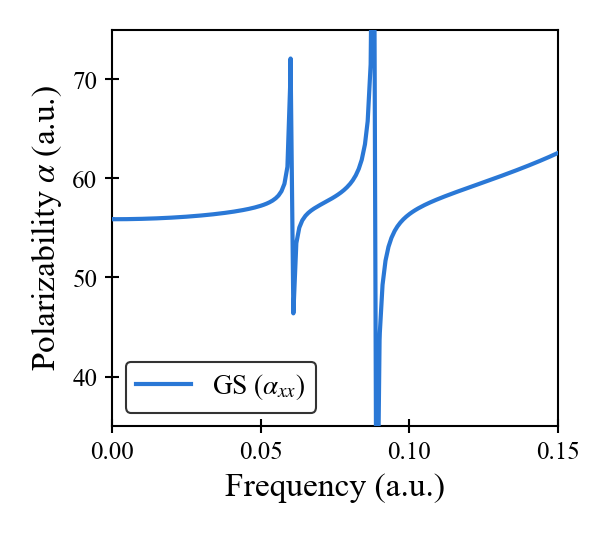} 
        \caption{}
    \end{subfigure}
    \begin{subfigure}{0.32\textwidth} 
        \includegraphics[width=\linewidth]{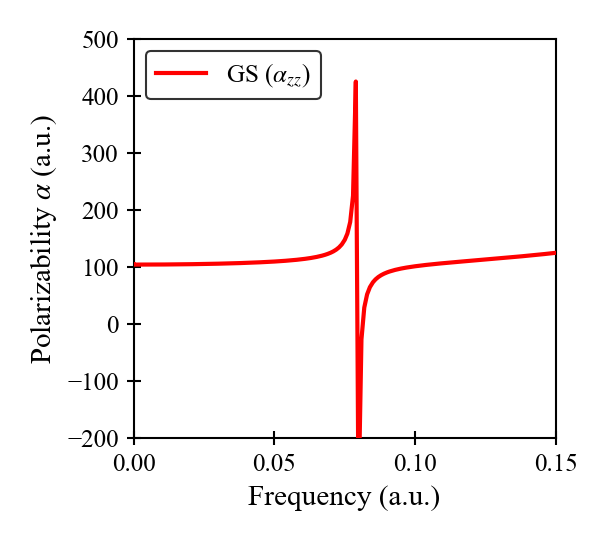} 
        \caption{}
    \end{subfigure}
    
    \caption{\label{fig:i2_dynamic_adc3} Ground state polarizability spectrum of I$_{2}$ with ADC(3/2). (a) Left panel is the electronic absorption spectrum of I$_{2}$. (b) Middle and (c) right panel are the $xx$ and $zz$ component of the ground state polarizability tensor.}
\end{figure*}

\begin{table}[tbp]
\caption{Ground-state isotropic polarizabilities  ($\alpha_{\mathrm{iso}}$, a.u.) of I$_2$ at different frequencies.}
\small
\setlength{\tabcolsep}{3pt}
\begin{tabular*}{\columnwidth}{@{\extracolsep{\fill}}lcccc@{}}
\dtoprule
$\omega$ (a.u.) & ADC(2) & ADC(3/2) & CCSD & Expt.\cite{maroulis1997electrooptical} \\
\midrule
0.00000 & 72.2 & 71.9 & 70.5 & 69.7 $\pm$ 1.8 \\
0.07198 & 78.1 & 81.8 & 75.5  & 86.8 $\pm$ 2.2 \\
0.07669 & 81.5 & 96.0 & 80.3   & 93.6 $\pm$ 3.4 \\
0.14014 & 80.6 & 80.8 & 78.8   & 95.3 $\pm$ 1.9 \\
\dbottomrule
\end{tabular*}
\label{tab:i2_ground}
\end{table}

Table~\ref{tab:i2_ground} compares the static and frequency-dependent isotropic polarizabilities of the $X\,{}^{1}\Sigma_g^{+}$ ground state of I$_2$ with experiment at the four frequencies for which measurements are available. The CCSD values were obtained with our four-component linear-response CCSD (4c-LR-CCSD) implementation,\cite{ChakrabortyFourComponentLRCC2025} so that the static and dynamic responses are treated on the same footing. In the static limit, all three methods agree well with the experimental value of $69.7\pm1.8$~a.u. CCSD is the closest (70.5~a.u.), while ADC(2) and ADC(3/2) give 72.2 and 71.9~a.u., respectively. The two ADC levels differ by only 0.3~a.u., indicating that the third-order terms have little effect on the static response. The values decrease slightly from ADC(2) to ADC(3/2) to CCSD, which suggests that a more complete treatment of electron correlation slightly reduces the static polarizability.

The frequency dependence is governed by the dipole-allowed transitions of I$_2$, and the corresponding pole structure is shown in Fig.~\ref{fig:i2_dynamic_adc3}. By symmetry, the parallel ($zz$) component of the $0_g^{+}$ ground state couples only to $0_u^{+}$ states, and the perpendicular ($xx$, $yy$) components couple only to $1_u$ states. Below 0.10~a.u., the ADC(3/2) absorption spectrum contains one strong parallel transition, to the $B\,{}^{3}\Pi_{0_u^{+}}$ state at about 0.080~a.u. It is flanked by two much weaker perpendicular transitions of $1_u$ symmetry, one at about 0.060~a.u. (1.65~eV), assigned to the $A\,{}^{3}\Pi_{1u}$ state, and the other at about 0.088~a.u. (2.40~eV). The lowest excited state, $A'\,{}^{3}\Pi_{2u}$, does not appear because its transition from the ground state is dipole forbidden ($\Delta\Omega=2$). Accordingly, $\alpha_{zz}$ shows a single strong pole at the $B$-state energy, whereas $\alpha_{xx}$ shows two weak poles at the $1_u$ energies. Since the $B$ state carries most of the oscillator strength, $\alpha_{zz}$ (about 103~a.u. in the static limit) dominates both the magnitude and the dispersion of the isotropic polarizability, while $\alpha_{xx}$ (about 56~a.u.) varies only slightly away from its poles.

This pole structure explains the behavior at the experimental frequencies. The two lower frequencies, $\omega=0.07198$ and 0.07669~a.u., lie between the $A\,1_u$ and $B\,0_u^{+}$ poles, on the steeply rising pre-resonant branch of $\alpha_{zz}$. At $\omega=0.07198$~a.u., all three methods underestimate the experimental value of $86.8\pm2.2$~a.u., by 8.7, 5.0, and 11.3~a.u. at the ADC(2), ADC(3/2), and CCSD levels, respectively. The second frequency, $\omega=0.07669$~a.u., lies only about 0.003~a.u. below the ADC(3/2) $B$-state pole. Here ADC(3/2) predicts a strong enhancement to 96.0~a.u., which is within the experimental uncertainty of $93.6\pm3.4$~a.u., whereas ADC(2) and CCSD give only 81.5 and 80.3~a.u. The much weaker enhancement obtained with the latter two methods indicates that they place the $B\,0_u^{+}$ state at a higher energy, farther from the probe frequency. At both frequencies, ADC(2) is also closer to the LR-CCSD reference than ADC(3/2). The good agreement between ADC(3/2) and experiment at $\omega=0.07669$~a.u. should therefore be interpreted with caution, as it depends on the position of a single near-resonant pole.

At $\omega=0.14014$~a.u., which lies above all three low-lying poles, the resonant enhancement of $\alpha_{zz}$ disappears. ADC(2), ADC(3/2), and CCSD give 80.6, 80.8, and 78.8~a.u., respectively. These values are lower than those at $\omega=0.07669$~a.u., whereas the experimental polarizability increases, and they underestimate the experimental value of $95.3\pm1.9$~a.u. by 14.5--16.5~a.u. This remaining discrepancy may arise from errors in the positions and intensities of the higher-lying excitations, the incomplete basis set, missing higher-order correlation, and the neglect of vibrational contributions.

Averaged over all four frequencies, ADC(3/2) gives the smallest mean absolute deviation from experiment (6.0~a.u.), compared with 9.5~a.u. for ADC(2) and 10.5~a.u. for CCSD. However, this ranking is dominated by the near-resonant point at $\omega=0.07669$~a.u. Correlation effects beyond second order hardly change the static polarizability of I$_2$, but near an electronic resonance they can change the dynamic response considerably, since the response is then dominated by the computed position of the nearest pole.

\begin{table}[tbp]
\caption{Ground-state isotropic polarizabilities ($\alpha_{\mathrm{iso}}$, a.u.) of AgX (X = F, Cl, Br) and AuX (X = H, F, Br, I).}
\small
\setlength{\tabcolsep}{3pt}
\begin{tabular*}{\columnwidth}{@{\extracolsep{\fill}}lccc@{}}
\dtoprule
Molecule & ADC(2) & ADC(3/2) & CCSD \\
\midrule

AgF  & 33.68 & 24.12 & 26.24 \\
AgCl & 47.98 & 42.41 & 43.15 \\
AgBr & 59.27 & 52.89 & 53.45 \\

\addlinespace

AuH  & 45.85 & 40.43 & 38.58 \\
AuF  & 43.52 & 32.32 & 33.27 \\
AuBr & 67.44 & 58.84 & 57.67 \\
AuI  & 86.23 & 76.52 & 73.97 \\

\dbottomrule
\end{tabular*}
\label{tab:ground_agx_aux}
\end{table}
Table~\ref{tab:ground_agx_aux} lists the static ground-state polarizabilities of the silver halides AgX (X = F, Cl, Br), gold hydride, and the gold halides AuX (X = F, Br, I). Since no experimental data are available for these molecules, CCSD is taken as the reference. Within each series, the polarizability increases steadily with the size of the halogen, from 26.24 to 53.45~a.u. along AgF--AgBr and from 33.27 to 73.97~a.u. along AuF--AuI at the CCSD level, reflecting the more diffuse valence electron density of the heavier halides. The gold compounds are also more polarizable than their silver analogues, by about 7~a.u. for the fluorides and 4~a.u. for the bromides. Although the Au $6s$ shell is relativistically contracted, the relativistically expanded and destabilized $5d$ shell is more easily polarized than the Ag $4d$ shell, and this probably outweighs the effect of the contraction.

ADC(3/2) reproduces the CCSD polarizabilities closely, with a mean absolute error of only 1.42~a.u. and a maximum deviation of 2.55~a.u. for AuI. Its errors do not have a systematic sign. ADC(3/2) slightly underestimates the CCSD values for the silver halides and AuF but overestimates them for AuH, AuBr, and AuI, so that the mean signed error is almost zero (0.17~a.u.). For most molecules the deviation stays within 3.5\%, and only AgF and AuH differ noticeably from CCSD, by 8\% and 5\%, respectively. ADC(2) behaves quite differently. It overestimates the CCSD polarizability for every molecule, by amounts ranging from 4.83~a.u. for AgCl to 12.26~a.u. for AuI, so that its mean signed and mean absolute errors are the same, 8.23~a.u., or about 19\% of the CCSD values on average. The fluorides are affected the most, with ADC(2) exceeding CCSD by 28\% for AgF and 31\% for AuF. The ADC(2) errors are also more scattered, with a standard deviation of 2.63~a.u. compared with 1.70~a.u. for ADC(3/2), so the second-order errors are not only larger but also less uniform. These deviations are an order of magnitude larger than those for the hydrogen halides, where ADC(2) and CCSD agree to within about 0.3~a.u. The systematic overestimation is consistent with the tendency of second-order perturbation theory to overestimate correlation effects involving the highly polarizable $d^{10}$ shell of the coinage metals. The third-order terms in ADC(3/2) largely remove this bias, making ADC(3/2) the more reliable of the two ADC levels for the ground-state polarizabilities of these transition-metal compounds.

\subsection{Excited State Polarizability}

\begin{table}[tbp]
\caption{Excitation energies ($E_{\mathrm{ext}}$, eV) and first-excited-state isotropic polarizabilities ($\alpha_{\mathrm{iso}}$, a.u.) of I$_2$.}
\small
\setlength{\tabcolsep}{3pt}
\begin{tabular*}{\columnwidth}{@{\extracolsep{\fill}}lcccccc@{}}
\dtoprule
& \multicolumn{2}{c}{ADC(2)}
& \multicolumn{2}{c}{ADC(3/2)}
& \multicolumn{2}{c}{CCSD} \\
\cmidrule(lr){2-3}
\cmidrule(lr){4-5}
\cmidrule(lr){6-7}
$\omega$ (a.u.)
& $E_{\mathrm{ext}}$
& $\alpha_{\mathrm{iso}}$
& $E_{\mathrm{ext}}$
& $\alpha_{\mathrm{iso}}$
& $E_{\mathrm{ext}}$
& $\alpha_{\mathrm{iso}}$
\\
\midrule
0.00000 & 1.63 & 69.33   & 1.48 & 81.72  & 1.61 & 90.29 \\
0.07198 & ---  & 1443.94 & ---  & -45.52 & ---  & ---   \\
0.07669 & ---  & -174.77 & ---  & 30.70  & ---  & ---   \\
0.14014 & ---  & 44.92   & ---  & 80.61  & ---  & ---   \\
\dbottomrule
\end{tabular*}
\label{tab:i2_excited}
\end{table}
As the first example of excited-state polarizabilities, we consider the lowest excited state of I$_2$ (Table~\ref{tab:i2_excited}). This state is assigned to $A'\,{}^{3}\Pi_{2u}$, which has $2_u$ symmetry in the relativistic $\Omega$ representation. It is the lowest spin--orbit component of the nonrelativistic $^{3}\Pi_u$ manifold, which splits into the $A'\,{}^{3}\Pi_{2u}$, $A\,{}^{3}\Pi_{1u}$, $B\,{}^{3}\Pi_{0_u^{+}}$, and $B'\,{}^{3}\Pi_{0_u^{-}}$ components. The $A'$ state is a doubly degenerate $\pm\Omega$ pair, and its transition from the $X\,{}^{1}\Sigma_g^{+}$ ($0_g^{+}$) ground state is electric-dipole forbidden because it requires $\Delta\Omega=2$. This is consistent with its absence from the ground-state absorption spectrum in Fig.~\ref{fig:i2_dynamic_adc3}. The excitation energies of the $A'$ state are 1.63, 1.48, and 1.61~eV at the ADC(2), ADC(3/2), and CCSD levels, respectively. ADC(2) and CCSD agree to within 0.02~eV, whereas the third-order terms in ADC(3/2) lower the excitation energy by 0.15~eV. Since the CCSD reference values are obtained from finite-field calculations, they are available only in the static limit.

The static polarizability of the $A'$ state depends much more strongly on the level of theory than its excitation energy. It increases from 69.33~a.u. at the ADC(2) level to 81.72~a.u. at the ADC(3/2) level, an increase of about 18\%, and reaches 90.29~a.u. at the CCSD level. ADC(2) therefore underestimates the CCSD value by about 23\%, and ADC(3/2) reduces this deviation to about 9.5\%. Although ADC(2) and CCSD give nearly the same excitation energy, their polarizabilities are very different. An accurate excitation energy does not guarantee an accurate response property, because the excited-state polarizability depends on the energies of, and the transition moments to, all the other states coupled to the $A'$ state. These couplings are restricted by symmetry. Electric-dipole transitions from the $2_u$ state can only reach gerade states with $\Delta\Omega=0$ or $\pm1$. The parallel component therefore couples the $A'$ state to $2_g$ states, and the perpendicular components couple it to $1_g$ and $3_g$ states. As the transition to the ground state is forbidden, the $\Delta^{n=0}$ term in Eq.~\ref{eq:gs_constri_delta} does not contribute, and the response of the $A'$ state is determined entirely by the $1_g$, $2_g$, and $3_g$ states. All these states lie above $A'$, so every pole of $\alpha^{f}(\omega)$ at positive frequency appears at $\omega=\omega_n-\omega_f$, and in the absence of damping the polarizability increases monotonically between successive poles.

The frequency-dependent results can be understood from this pole structure. At the ADC(2) level, the polarizability rises from 69.33~a.u. in the static limit to 1443.94~a.u. at $\omega=0.07198$~a.u. and then changes sign to $-174.77$~a.u. at $\omega=0.07669$~a.u. Such a divergence followed by a sign change is the signature of a pole between the two frequencies, i.e., of a gerade state lying 1.96--2.09~eV above the $A'$ state, or about 3.6--3.7~eV above the ground state. The very large value at $\omega=0.07198$~a.u. further indicates that this pole lies just above that frequency. ADC(3/2) gives a different picture. Its polarizability is already negative at $\omega=0.07198$~a.u. ($-45.52$~a.u.) and then increases to 30.70~a.u. at $\omega=0.07669$~a.u. Since the response can only increase between poles, the change from 81.72~a.u. in the static limit to a negative value at $\omega=0.07198$~a.u. means that the corresponding pole has moved below 0.07198~a.u., and the values at both 0.07198 and 0.07669~a.u. are consistent with the rising branch above it. In ADC(3/2), the gerade state responsible for this pole therefore lies less than 1.96~eV above the $A'$ state, i.e., below about 3.44~eV relative to the ground state. At $\omega=0.14014$~a.u., both methods give positive values again, 44.92~a.u. for ADC(2) and 80.61~a.u. for ADC(3/2), but they still differ by almost a factor of two. The comparison of the two methods shows that the third-order terms lower the energy of this gerade state relative to $A'$ enough to move its pole across the probe frequency of 0.07198~a.u. In the static limit, the third-order terms change the polarizability by less than 20\%, but near a resonance they can even reverse its sign. Excited-state dynamic polarizabilities are therefore much more sensitive to the electronic-structure treatment than either the static polarizabilities or the excitation energies.


\begin{table}[tbp]
\caption{First-excited-state excitation energies ($E_{\mathrm{ext}}$, eV) and isotropic polarizabilities ($\alpha_{\mathrm{iso}}$, a.u.) of AgX (X = F, Cl, Br) and AuX (X = H, F, Br, I).}
\small
\setlength{\tabcolsep}{3pt}
\begin{tabular*}{\columnwidth}{@{\extracolsep{\fill}}lcccccc@{}}
\dtoprule
\multirow{2}{*}{Molecule}
& \multicolumn{2}{c}{ADC(2)}
& \multicolumn{2}{c}{ADC(3/2)}
& \multicolumn{2}{c}{CCSD} \\

\cmidrule(lr){2-3}
\cmidrule(lr){4-5}
\cmidrule(lr){6-7}

& $E_{\mathrm{ext}}$
& $\alpha_{\mathrm{iso}}$
& $E_{\mathrm{ext}}$
& $\alpha_{\mathrm{iso}}$
& $E_{\mathrm{ext}}$
& $\alpha_{\mathrm{iso}}$
\\

\midrule

AgF  & 1.82 & 57.73 & 3.56 & 45.78 & 2.66 & 54.41 \\
AgCl & 2.60 & 61.61 & 3.48 & 66.53 & 3.03 & 74.04 \\
AgBr & 2.66 & 72.71 & 3.30 & 86.36 & 3.07 & 94.14 \\

\addlinespace

AuH  & 2.64 & 37.24 & 2.89 & 41.83 & 2.88 & 46.09 \\
AuF  & 1.10 & 30.22 & 1.69 & 32.53 & 1.53 & 38.42 \\
AuBr & 1.65 & 59.69 & 2.28 & 68.55 & 2.02 & 74.65 \\
AuI  & 1.23 & 67.46 & 1.72 & 72.08 & 1.60 & 89.06 \\

\dbottomrule
\end{tabular*}
\label{tab:excited_agx_aux}
\end{table}

Table~\ref{tab:excited_agx_aux} presents the excitation energies and static isotropic polarizabilities of the first excited state of the silver halides AgX (X = F, Cl, Br), gold hydride, and the gold halides AuX (X = F, Br, I), computed at the ADC(2), ADC(3/2), and CCSD levels. As for the ground state, CCSD is taken as the reference in the absence of experimental data. The gold compounds have much lower excitation energies than their silver analogues. At the CCSD level, the excitation energy drops from 2.66~eV in AgF to 1.53~eV in AuF, and from 3.07~eV in AgBr to 2.02~eV in AuBr, and the same ordering is found at both ADC levels. This lowering is consistent with the well-known relativistic effects in gold.\cite{Pyykko1988,Pyykko2004gold} The low-lying excited states of these molecules are expected to have substantial metal $d\rightarrow s$ character, i.e., they correlate with the $d^{9}s^{1}$ configuration of the M$^{+}$ ion. The scalar relativistic stabilization of the Au $6s$ orbital and the destabilization of the Au $5d$ shell make this $d$--$s$ gap much smaller in gold than in silver. In addition, the spin--orbit splitting of the $5d$ shell in gold is much larger than that of the $4d$ shell in silver, which pushes the lowest spin--orbit component of the $d^{9}s^{1}$ manifold further down in energy. Since all the present calculations use the four-component Hamiltonian, the scalar relativistic and spin--orbit contributions to this lowering cannot be separated here. Within each series, the trends are less regular. In the silver series, the CCSD and ADC(2) excitation energies increase from AgF to AgBr, whereas the ADC(3/2) values decrease. In the gold series, the excitation energy increases from AuF to AuBr and then decreases again for AuI at all three levels.

For the excitation energies, ADC(2) underestimates the CCSD values for all seven molecules, whereas ADC(3/2) overestimates them for all seven, so that the two ADC levels bracket the CCSD result in every case. For AgF and AgCl, the two methods deviate from CCSD by similar amounts in opposite directions, $-0.84$ and $+0.90$~eV for AgF and $-0.43$ and $+0.45$~eV for AgCl at the ADC(2) and ADC(3/2) levels, respectively, and neither method is close to CCSD for AgF. The ADC(3/2) error decreases steadily along the silver series, and for AgBr it is clearly smaller than the ADC(2) error ($+0.23$ versus $-0.41$~eV). For the gold compounds, ADC(3/2) performs much better than ADC(2). It agrees almost exactly with CCSD for AuH ($+0.01$~eV, compared with $-0.24$~eV for ADC(2)), and its deviations for AuF, AuBr, and AuI (0.12--0.26~eV) are smaller than those of ADC(2) (0.37--0.43~eV). The mean absolute deviations over all seven molecules are 0.44~eV for ADC(2) and 0.30~eV for ADC(3/2), and for the gold compounds alone they are 0.35 and 0.14~eV, respectively. Going beyond second order therefore improves the excitation energies of these heavy-element systems, although for AgF and AgCl the third-order correction overshoots the CCSD value by about as much as ADC(2) undershoots it.

Turning to the excited-state polarizabilities, CCSD gives the largest value for every molecule except AgF, for which ADC(2) is slightly higher. In the silver series, the CCSD polarizability increases steadily from 54.41~a.u. for AgF to 74.04~a.u. for AgCl and 94.14~a.u. for AgBr, following the increasing polarizability of the heavier halogen. ADC(3/2) reproduces this trend well and underestimates the CCSD values by a nearly constant amount, 8.63, 7.51, and 7.78~a.u. for AgF, AgCl, and AgBr, respectively. ADC(2) behaves much less uniformly. It overestimates the CCSD value for AgF by only 3.32~a.u., and is therefore closer to CCSD than ADC(3/2) for this molecule, but it underestimates the values for AgCl and AgBr by 12.43 and 21.43~a.u., respectively.

The gold compounds show a broader range of excited-state polarizabilities, with the CCSD values increasing from 38.42~a.u. for AuF to 89.06~a.u. for AuI. ADC(3/2) again follows the overall trend but underestimates the CCSD values for all four molecules. The deviations are moderate for AuH, AuF, and AuBr, at 4.26, 5.89, and 6.10~a.u., respectively, but increase to 16.98~a.u. (19\%) for AuI, which is the largest ADC(3/2) error in the present data set. ADC(2) also underestimates the CCSD polarizabilities, and more severely, with deviations of 8.85, 8.20, 14.96, and 21.60~a.u. for AuH, AuF, AuBr, and AuI, respectively. For AuH, ADC(3/2) reduces the ADC(2) error by about a factor of two.

Over all seven molecules, the mean absolute deviation from CCSD is 13.0~a.u. for ADC(2) and 8.2~a.u. for ADC(3/2). ADC(3/2) is therefore the more reliable of the two ADC levels for the excited-state polarizabilities of these molecules, with AgF as the only exception, and its advantage is largest for the bromides, where it reduces the ADC(2) error by more than a factor of two. These errors are, however, much larger than those for the ground state, where ADC(3/2) deviates from CCSD by only 1.42~a.u. on average. ADC(2) also behaves differently for the two states. It overestimates the ground-state polarizabilities of all these molecules but underestimates the excited-state values for all of them except AgF. The excited-state response is thus considerably more sensitive to the treatment of electron correlation than the ground-state response.

\subsection{Magic Wavelength of Mercury}

\begin{figure}
\centering
    \begin{subfigure}{0.45\textwidth} 
        \includegraphics[width=\linewidth]{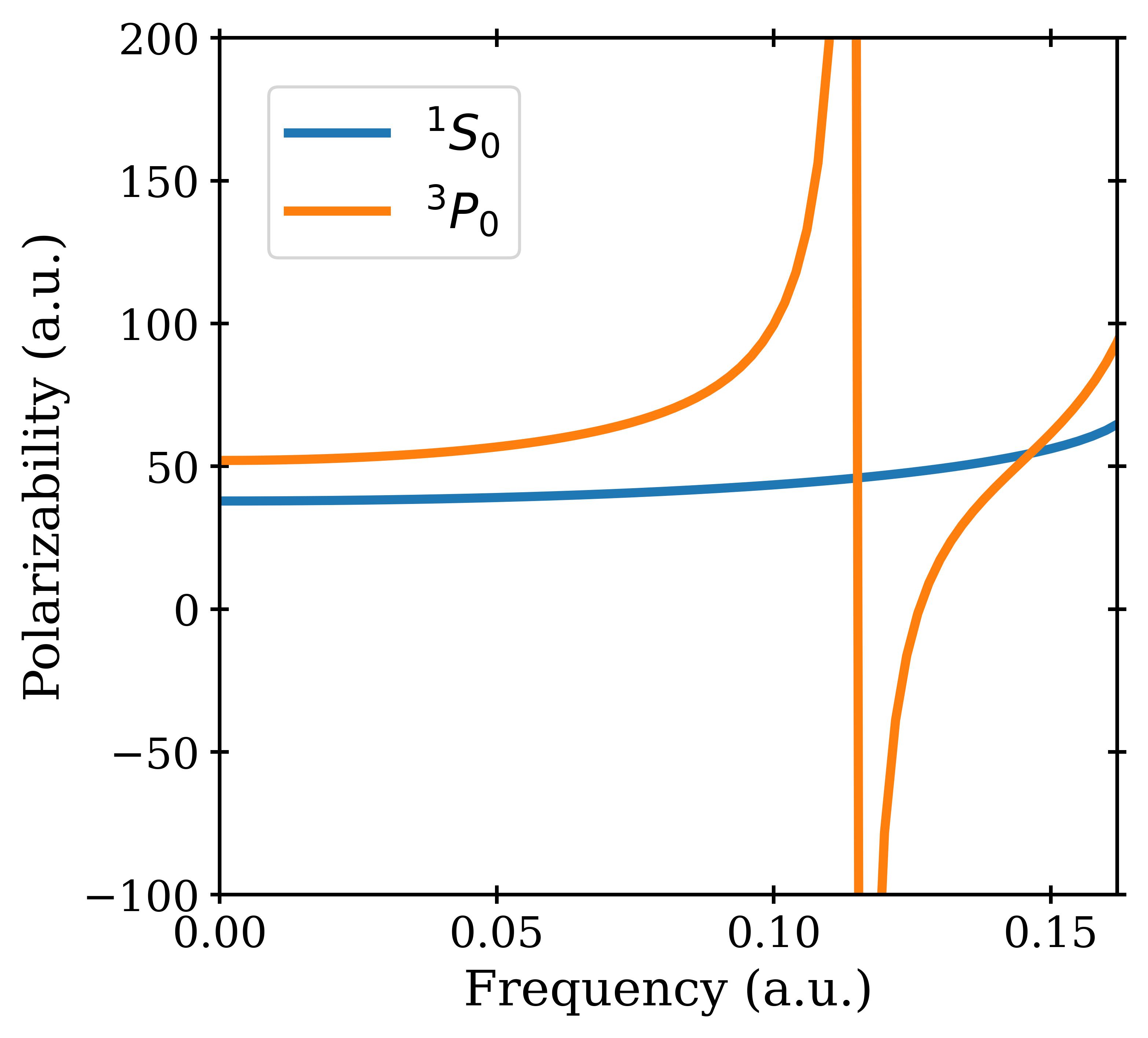} 
        \caption{}
        \label{fig:sub1f}
    \end{subfigure}

    \caption{\label{fig:hg_magic} Dynamic dipole polarizabilities of states $^1S_0$ and $^3P_0$ of Hg as a function of frequency using 4c-ADC(3/2)}
\end{figure}


We now turn to the magic wavelength of the Hg atom. In an optical lattice clock, the atoms are held in a lattice formed by laser light, which shifts the energies of both clock states through the AC Stark effect. At the magic wavelength, the dynamic polarizabilities of the two clock states, here the ground $^1S_0$ and the metastable $^3P_0$ states, become equal, so that the differential light shift of the clock transition vanishes. Operating the lattice at this wavelength is essential for high-precision optical lattice clocks,\cite{Katori2003,Ludlow2015} and the magic wavelength of Hg has been studied both theoretically and experimentally.\cite{Hachisu08Trapping,Yi2011Hg,McFerran2012Hg} Its determination requires accurate frequency-dependent polarizabilities of both the ground state and an excited state, which makes it a good test case for the present relativistic ADC implementation. We have computed the dynamic dipole polarizabilities of the $^1S_0$ and $^3P_0$ states over the frequency range 0--0.16~a.u. at the 4c-ADC(3/2) level, and the resulting dispersion curves are shown in Fig.~\ref{fig:hg_magic}.

The ground-state polarizability increases smoothly and monotonically over the whole frequency range, from about 37~a.u. in the static limit to about 60~a.u. at 0.16~a.u. The $^3P_0$ state shows a much stronger frequency dependence. Already in the static limit, its polarizability (about 52~a.u.) is considerably larger than that of the ground state, reflecting the more diffuse and more easily polarized electron density of the excited state. As the frequency increases, the $^3P_0$ polarizability rises sharply and diverges near 0.115~a.u., which corresponds to the pole of the $6s6p\,^3P_0 \rightarrow 6s7s\,^3S_1$ electric-dipole transition. The position of this pole agrees with the computed $^3P_0$--$^3S_1$ excitation energy, which provides a direct check of the excited-state response implementation, and it is close to the experimental line at 404.7~nm (0.1126~a.u.).\cite{Hachisu08Trapping} The $^3P_0$ pole is also much broader than the first pole of the ground-state spectrum in Fig.~\ref{fig:hg_rel_vs_nonrel}, which arises from the spin-forbidden $^1S_0 \rightarrow {}^3P_1$ transition. This is consistent with the much larger oscillator strength of the spin-allowed $^3P_0 \rightarrow {}^3S_1$ transition.

Above the pole, the $^3P_0$ polarizability rises again from large negative values and crosses the ground-state curve at about 0.145~a.u. At this frequency, the two clock states have the same polarizability and therefore experience the same light shift. The corresponding magic wavelength is 314.2~nm at the 4c-ADC(3/2) level. This value is considerably shorter than the experimental magic wavelength of 362.57~nm\cite{Yi2011Hg,McFerran2012Hg} and the CI+MBPT prediction of 360~nm;\cite{Hachisu08Trapping} in frequency, the computed crossing lies at 0.145~a.u. compared with 0.126~a.u. from experiment. The magic frequency lies on the steeply rising branch above the $^3P_0 \rightarrow {}^3S_1$ pole, where the $^3P_0$ polarizability changes rapidly with frequency. Its position is therefore very sensitive to the position and strength of this pole and to the contributions of the higher-lying $6s6d$ and Rydberg states. These states are not well described with the s-aug-dyall.v2z basis set and the truncated virtual space used here, and missing higher-order correlation in the $^3P_0$ response may also contribute. A more accurate prediction of the magic wavelength would therefore require larger and more diffuse basis sets together with a higher-level treatment of electron correlation.

\section{Conclusion}

We have presented the implementation of linear-response theory within the four-component Dirac--Coulomb algebraic diagrammatic construction framework for frequency-dependent electric dipole polarizabilities of both ground and excited electronic states. The formulation is based on the intermediate state representation, which gives direct access to the excited-state wave functions and allows a state-specific construction of the excited-state response function through a shifted and projected ADC matrix. The resulting response equations are solved iteratively as linear systems, without any explicit matrix inversion. The method has been implemented at the ADC(2) and ADC(3/2) levels in the BAGH program package.

The method has been tested on the Hg atom, the hydrogen halides, I$_2$, and a series of silver and gold compounds, all of which show sizable relativistic effects. For the ground-state polarizability spectrum of Hg, the four-component treatment is necessary even at the qualitative level. The spin--orbit-induced $^1S_0 \rightarrow {}^3P_1$ pole is completely absent in the non-relativistic calculation, and the spin-allowed $^1S_0 \rightarrow {}^1P_1$ pole is shifted to a much lower frequency without relativity. ADC(2) and ADC(3/2) give very similar spectra for Hg, owing to the predominantly single-excitation character of its low-lying excited states. The relative positions of the spin-forbidden and spin-allowed poles are comparable to those obtained at the CCSD level by Yuan \textit{et al.}\cite{YuanGPULRCC2024}

For the ground-state static polarizabilities, ADC(3/2) is in close agreement with CCSD. The two methods differ by less than 0.25~a.u. for the hydrogen halides and by 1.42~a.u. on average for the silver and gold compounds. ADC(2) is also close to CCSD for the hydrogen halides, but it systematically overestimates the polarizabilities of the silver and gold compounds, by about 19\% on average. The third-order terms in ADC(3/2) largely remove this bias. For I$_2$, all three methods agree well with experiment in the static limit, but near an electronic resonance the dynamic polarizability depends strongly on the computed position of the dominant $B\,0_u^{+}$ pole.

The excited-state polarizabilities are considerably more sensitive to the level of theory than the ground-state ones. For the $A'\,2_u$ state of I$_2$, ADC(2) and CCSD give nearly the same excitation energy, but ADC(2) underestimates the CCSD polarizability by about 23\%, and ADC(3/2) reduces this error to about 9.5\%. The frequency-dependent polarizability of this state is even more sensitive. The third-order terms move a gerade state coupled to $A'$ across the probe frequency, and the polarizability at that frequency changes sign. For the silver and gold compounds, the mean absolute deviation from CCSD is 13.0~a.u. for ADC(2) and 8.2~a.u. for ADC(3/2), compared with only 1.42~a.u. for the ground-state polarizabilities at the ADC(3/2) level. ADC(2) also overestimates the ground-state polarizabilities of these molecules but underestimates the excited-state values in almost all cases. This higher sensitivity arises because the excited-state response depends on the energies of, and transition moments to, all the states coupled to the target state, and an accurate excitation energy alone does not guarantee an accurate response property. Although ADC(3/2) is the more reliable of the two ADC levels for excited-state polarizabilities, its errors with respect to CCSD remain significant, particularly for AuI.

Finally, as a practical application, the dynamic polarizabilities of the $^1S_0$ and $^3P_0$ clock states of Hg have been used to determine the magic wavelength of the clock transition. The 4c-ADC(3/2) value of 314.2~nm is shorter than the experimental value of 362.57~nm.\cite{Yi2011Hg,McFerran2012Hg} The magic wavelength lies on the steep branch above the $^3P_0 \rightarrow {}^3S_1$ pole, and is therefore very sensitive to the description of the excited-state response, which is consistent with the above observations. The present work extends relativistic ADC theory beyond excitation energies and first-order properties to frequency-dependent response functions of both ground and excited states. Future work will focus on improving the computational efficiency of the implementation, so that larger basis sets can be used, and on the extension to higher-order response properties.

\section*{Data Availability}

All data supporting the findings of this study are included in the article and its Supporting Information.

\section*{Supporting Information}
See the supporting information for the programmable expressions used in the implementation of the 4c-ADC(2) and 4c-ADC(3/2) linear-response method for ground- and excited-state polarizabilities.

\begin{acknowledgement}
The authors acknowledge financial support from IIT Bombay and the DST-SERB CRG project (Project No. CRG/2023/002558). S.C. acknowledges the Prime Minister's Research Fellowship (PMRF). The authors also acknowledge the IIT Bombay supercomputing facility and the C-DAC supercomputing resources (PARAM Smriti and PARAM Brahma) for computational time.
\end{acknowledgement}

\bibliography{references_jctc}

\end{document}